\documentclass[11pt]{article}
\usepackage[a4paper,margin=1in]{geometry}
\usepackage[T1]{fontenc}
\usepackage[utf8]{inputenc}
\usepackage{lmodern}
\usepackage{amsmath,amssymb,bm}
\usepackage{graphicx}
\usepackage{placeins}

\usepackage{booktabs}
\usepackage{array}
\usepackage{algorithm}
\usepackage{algpseudocode}
\usepackage[numbers,sort&compress]{natbib}
\usepackage[hidelinks]{hyperref}

\newcommand{\M}{\mathbb{M}}
\newcommand{\J}{\mathbb{J}}
\newcommand{\dt}{\Delta t}
\newcommand{\lmax}{\lambda_{\max}}
\newcommand{\xih}{\hat{\bm{\xi}}}
\newcommand{\arr}[1]{\texttt{#1}}
\DeclareMathOperator{\tr}{tr}
\algrenewcommand\algorithmiccomment[1]{\hfill$\triangleright$ #1}

\title{Moving mesh adaptation on graphics processing units\\ with applications in gas dynamics}
\author{Maurice S. Fabien
\\
mfabien@wisc.edu, mfabien@mit.edu
\\
Department of mathematics, University of Wisconsin-Madison
\\
Schwarzman College of Computing, Massachusetts Institute of Technology
}
\date{ }

\begin{document}
\maketitle

\begin{abstract}
We present a GPU implementation of a moving mesh method on unstructured meshes of triangles. The
mesh keeps its connectivity, and its vertices are moved by a variational mesh equation, which we
integrate on the device at every time step with an explicit stabilised Runge--Kutta method. Sums of
element contributions at vertices are computed without race conditions and without colouring. The
mesh movement and the flow solver run entirely on the GPU, with no communication with the host
inside the time loop. To our knowledge this is the first GPU implementation of a variational
moving mesh method on simplicial meshes. We show that the share of a time step spent on the mesh
falls as the polynomial degree of the flow solver rises, and we compare the mesh movement with an implementation of the same algorithm on a 64-core CPU node, where one GPU is several times faster.  
The mesh adaptivity and numerical scheme are processed on the device, so that the entire solver pipeline is GPU accelerated.  We verify the meshes with standard benchmark problems. Numerical examples include the adaptation of a mesh to a prescribed function and three problems for the Euler equations: an isentropic vortex, a two-dimensional Riemann problem and the double Mach reflection.
\end{abstract}

\section{Introduction}

Solutions of hyperbolic conservation laws contain shocks and contact discontinuities that occupy a
small part of the domain, and adaptive meshes were introduced to resolve them without refining
everywhere \citep{BergerColella1989}. On graphics processing units (GPUs), now widely used for flow
solvers \citep{NiemeyerSung2014,RocconEtAl2026}, adaptation has mostly meant refinement, in which
elements are added and removed during the computation. In many codes part of that work stays on
the CPU, and implementations that keep it entirely on the device have appeared more recently
\citep{BeckingsaleEtAl2015,GiulianiKrivodonova2019,MenshovPavlukhin2020}. A moving mesh method
adapts differently: the number of elements and their connectivity never change, and only the
vertices move \citep{BuddHuangRussell2009}. Fixed arrays are what a GPU handles best, so the
approach should suit one. The obstacle is the equation that moves the vertices, a stiff system
that couples the whole mesh and has to be advanced at every time step.


In this work we present a moving mesh method on unstructured meshes of triangles that runs
entirely on the GPU. The mesh equation is integrated on the device at every time step with an
explicit stabilised Runge--Kutta method, which requires neither a linear solve nor a sum over the
whole mesh. The sums of element contributions at vertices that the method needs are computed
without race conditions and without colouring the mesh. The mesh movement is coupled to a flow
solver for the Euler equations through the mesh velocity, so the solution is never transferred
between meshes, and the whole time loop runs on the device without communication with the host. To
our knowledge this is the first GPU implementation of a variational moving mesh method on
simplicial meshes. Related earlier GPU work optimises meshes of quadrilaterals and hexahedra with an
implicit solver applied at intervals \citep{CamierEtAl2023}, or works on triangles but solves the
mesh equation on the host \citep{ZhengEtAl2025}. Other GPU codes move the mesh with a prescribed or
Lagrangian velocity \citep{WangJiPan2026,AygunEtAl2026}, or replace the mesh equation by a trained
neural network \citep{ZhangEtAl2024}.

Adaptive methods for finite element discretizations are commonly divided into $h$-, $p$- and $r$-methods. The first add and remove
elements, the second vary the polynomial degree, and the third, also called moving mesh methods,
keep the elements and their connectivity and relocate the vertices
\citep{BuddHuangRussell2009,HuangRussell2011}. Moving mesh methods are classified in turn by how the
vertices are moved \citep{HuangRussell2011}. Velocity-based methods prescribe a mesh velocity, often
one motivated by the Lagrangian description of a fluid, and integrate it in time. Location-based
methods determine the vertex positions directly. Many of these are variational: the mesh minimises
a functional that measures the difficulty of the computation, such as the energy of a harmonic map
\citep{Dvinsky1991}, and the moving mesh PDE method moves the mesh along the gradient flow of such
a functional \citep{HuangRenRussell1994}. Others derive the mesh from optimal transport, which
leads to an equation of Monge--Amp\`ere type \citep{BuddWilliams2009}. We use the moving mesh PDE
method in the discrete form of~\citep{HuangKamenski2015}, in which the mesh
equation is a system of ordinary differential equations for the vertex positions, assembled from
simple operations on each element.

The movement of the mesh is typically taken into account in the discretisation of the physical
equations in one of two ways \citep{HuangRussell2011}. In the rezoning approach the mesh is updated
at each time level, the solution is interpolated from the old mesh to the new one, and the
equations are then advanced on a mesh that is held fixed during the step; the finite volume method
of \citep{TangTang2003} is of this kind. In the quasi-Lagrange approach the mesh points move
continuously in time, and their motion enters the discrete equations as an additional convective
term, so that no interpolation is needed. Moving mesh discontinuous Galerkin methods of this kind
were developed in \citep{LuoHuangQiu2019,ZhangHuangQiu2022}. We follow the quasi-Lagrange approach.

The MMPDElab implementation integrates the mesh equation with an implicit solver for stiff systems or, optionally, with a standard explicit Runge--Kutta method \citep{Huang2019}. Both
have a drawback on a GPU. An implicit step requires the solution of a system that couples all
vertices, and an iterative solver for that system computes sums over the whole mesh at every
iteration. A standard explicit method avoids both but needs a number of steps proportional to the
stiffness. We use an explicit stabilised Runge--Kutta method of Chebyshev type, for which the
stable step per evaluation of the right-hand side grows in proportion to the number of stages
\citep{vanderHouwenSommeijer1980}. Each stage is one pass over the elements and one over the
vertices, with no sum over the mesh. The choice of integrator is examined in
Section~\ref{sec:problem}.

The sums at vertices are a second difficulty. The metric tensor that drives the mesh and the mesh
equation itself are assembled from contributions of the elements around each vertex, and with one
thread per element several threads write to the same vertex. This race was noted in
\citep{GiulianiKrivodonova2019} for methods that move mesh vertices, where a colouring of the mesh
is suggested as the remedy. We avoid colouring by splitting each such operation into two passes:
one thread per element computes its contributions and stores them, and one thread per vertex then
collects the contributions addressed to it, so that every thread writes only to its own location
(Section~\ref{sec:race}). The remaining steps of the method, among them a global normalisation of
the metric and the location of each vertex in the new mesh, are arranged in the same way.

We verify the mesh movement on its own against published results for a prescribed function
\citep{HuangKamenskiRussell2015}, and the complete method on standard problems for the Euler
equations: an isentropic vortex, a two-dimensional Riemann problem \citep{LaxLiu1998} and the double
Mach reflection \citep{WoodwardColella1984}. On a moving mesh the scheme keeps its order of accuracy, and a moving mesh of 10,000 elements gives thinner shocks than a uniform mesh of 640,000. Moving the mesh takes 40--59\% of a time step for linear elements and 9--20\% for cubic ones, and on its own it runs 4 to 21 times faster on one GPU than on 64 processor cores.

We state the discontinuous Galerkin method on a moving mesh and the mesh equation in
Section~\ref{sec:method}, and examine the mesh equation as a problem for the GPU in
Section~\ref{sec:problem}, where we choose the integrator. The data structures and the parallel
algorithms follow in Section~\ref{sec:impl}. We verify the method on the examples of
Section~\ref{sec:examples} and report timings in Section~\ref{sec:perf}.

\section{The moving mesh discontinuous Galerkin method}\label{sec:method}

\subsection{Flow equations on a moving mesh}\label{sec:flow}

We consider a system of $M$ conservation laws in two space dimensions,
\begin{equation}\label{eq:euler}
\partial_t U + \nabla\cdot F(U) = 0,
\end{equation}
for $U(\bm{x},t)\in\mathbb{R}^M$ on a polygonal domain $\Omega\subset\mathbb{R}^2$, with initial and boundary conditions. In the examples it is the Euler equations, $U=(\rho,\rho u,\rho v,E)^T$, for
an ideal gas with $\gamma=1.4$.

The domain is divided into $N$ triangles $K_i(t)$ with $N_v$ vertices $\bm{x}_j(t)$, and the
connectivity is fixed. Within a time step each vertex moves with constant velocity. The triangles
therefore remain straight-sided, and the mesh velocity $\dot{\bm{x}}(\bm{x},t)$, interpolated
linearly from the vertex velocities, is continuous and piecewise linear.

Each element is the image of the reference triangle $\hat K$ with vertices $(0,0)$, $(1,0)$ and
$(0,1)$ under the map
\begin{equation}\label{eq:map}
\bm{x} = \bm{x}_{i,1}(t)\,(1-r-s) + \bm{x}_{i,2}(t)\,r + \bm{x}_{i,3}(t)\,s,
\end{equation}
where $\bm{x}_{i,1}$, $\bm{x}_{i,2}$, $\bm{x}_{i,3}$ are the vertices of $K_i$ in counter-clockwise
order. The Jacobian matrix of the map,
$J_i(t)=\bigl(\bm{x}_{i,2}-\bm{x}_{i,1},\ \bm{x}_{i,3}-\bm{x}_{i,1}\bigr)$, is constant on the
element, and $|K_i|=\tfrac12\det J_i$.

On $\hat K$ we take the polynomials of degree at most $p$ and a basis $\hat\phi_k$,
$k=0,\dots,N_p-1$, with $N_p=(p+1)(p+2)/2$, normalised so that the mean of
$\hat\phi_k\hat\phi_l$ over $\hat K$ is $\delta_{kl}$. The basis functions on $K_i(t)$ are
$\phi_k(\bm{x},t)=\hat\phi_k(r,s)$; they move with the element. The solution on $K_i$ is
approximated by
\begin{equation}\label{eq:expansion}
U_i(\bm{x},t) = \sum_{k=0}^{N_p-1} c_{i,k}(t)\,\phi_k(\bm{x},t),
\end{equation}
and the coefficients $c_{i,k}\in\mathbb{R}^M$ are the degrees of freedom.

Since a basis function is constant along the trajectories of the mesh points, the Reynolds
transport theorem applied to $U\phi_k$ on $K_i(t)$ produces the flux $F(U)-U\otimes\dot{\bm{x}}$ in
place of $F(U)$. The approximation is two-valued on the edges, and there the normal component of
this flux is replaced by a numerical flux $\widehat H(U_i,U_j,\bm{n})$, which we assume to be
consistent and monotone. With the normalisation of the basis this gives
\begin{equation}\label{eq:ale}
\frac{d}{dt}\bigl(|K_i|\,c_{i,k}\bigr)
 = \int_{K_i(t)} \bigl(F(U_i)-U_i\otimes\dot{\bm{x}}\bigr)\cdot\nabla\phi_k\,d\bm{x}
 - \sum_{j\in\mathcal{N}_i}\int_{e_{ij}(t)} \widehat H(U_i,U_j,\bm{n}_{ij})\,\phi_k\,ds,
\end{equation}
where $\mathcal{N}_i$ is the set of elements that share an edge $e_{ij}$ with $K_i$ and
$\bm{n}_{ij}$ is the unit normal on that edge pointing out of $K_i$.

Equation \eqref{eq:ale} is a system of ordinary differential equations for the quantities
$|K_i|\,c_{i,k}$, which we integrate with an explicit Runge--Kutta method. The areas $|K_i|$ are
integrated by the same method from
$d|K_i|/dt=\int_{\partial K_i}\dot{\bm{x}}\cdot\bm{n}\,ds$, so that a constant state is preserved at
every stage (the geometric conservation law). For solutions with shocks a limiter is applied to the
coefficients after each stage. The mesh moves continuously in time, and the solution is never
interpolated from one mesh to another.

The moving mesh thus enters the flow solver in two ways only: through the mesh velocity in the
fluxes, and through the geometry of the elements, that is $J_i$, $|K_i|$ and $\nabla\phi_k$, which
changes at every stage.

\subsection{Metric tensor}\label{sec:metric}

The moving mesh method controls the size, shape and orientation of the elements through a symmetric
positive definite matrix $\M$ defined at the vertices. We compute it from the Hessian of one scalar
component $q$ of the solution (density in the numerical examples below).

Let $q_K$ be the projection of $q$ onto the polynomials of degree at most two on element $K$, let
$\lambda_i$ be the piecewise linear function that equals one at vertex $i$ and zero at the other
vertices, and let $\omega_i$ be the union of the elements that contain vertex $i$. The Hessian at
vertex $i$ is recovered from
\begin{equation}\label{eq:hessian}
\begin{aligned}
\frac{|\omega_i|}{3}\,H_i = \sum_{K\subset\omega_i}\Bigl[
 &-\nabla\lambda_i\otimes\Bigl(\int_K \nabla q_K\,d\bm{x}
 -\frac12\sum_{e\subset\partial K\setminus\partial\Omega}\bm{n}_e\int_e (q_K-q_{K'})\,ds\Bigr)\\
 &+\int_{\partial K\cap\partial\Omega}\lambda_i\,\bm{n}\otimes\nabla q_K\,ds\Bigr],
\end{aligned}
\end{equation}
where $K'$ is the element across edge $e$ and $\bm{n}_e$ the unit normal pointing out of $K$. The
matrix so obtained is not symmetric in general, and $H_i$ is replaced by
$\tfrac12(H_i+H_i^T)$. Equation \eqref{eq:hessian} is the second derivative of $q$ in weak form,
tested with $\lambda_i$ and divided by the integral of $\lambda_i$. The first term recovers the
second derivatives from the variation of the gradient from one element to the next. The second
accounts for the jumps of the discontinuous solution across the edges, and the third is the
boundary term of the integration by parts.

With $|H_i|$ denoting $H_i$ with its eigenvalues replaced by their absolute values, the metric is
\begin{equation}\label{eq:metric}
\M_i = \det\bigl(I+|\tilde H_i|/\alpha\bigr)^{-1/6}\,\bigl(I+|\tilde H_i|/\alpha\bigr),
\end{equation}
which is the metric of~\citep{HuangKamenski2015,ZhangHuangQiu2022} up to a constant
factor. The constant $\alpha$ is defined implicitly, as in those references, by
\begin{equation}\label{eq:alpha}
\sum_K |K|\,\det\bigl(\alpha I+\bar H_K\bigr)^{1/3} = 2\sum_K |K|\,\det\bigl(\bar H_K\bigr)^{1/3},
\qquad \bar H_K = \tfrac13\sum_{i\in K}|H_i|.
\end{equation}
For simplicity, we do not let $\alpha$ fall below either of two bounds,
\begin{equation}\label{eq:alphamin}
\alpha \ge \frac{\max q-\min q}{|\Omega|}, \qquad
\alpha \ge \frac{10^3\,\epsilon\,\max|q|}{2\min_K|K|},
\end{equation}
where $\epsilon$ is the machine precision; the second keeps $\alpha$ above round-off.

In $|\tilde H_i|$ the eigenvalues of $|H_i|$ are capped at $\Lambda\alpha$, so that the metric
requests an element aspect ratio of at most $\sqrt{1+\Lambda}$; without the cap the recovered
Hessian at a discontinuity grows without bound as the mesh is refined. Finally $\M$ is smoothed by
two sweeps. In each sweep the three vertex values of an element are averaged, and each vertex then
takes the area-weighted mean of these averages over the elements of $\omega_i$. The element metric
$\M_K$ used below is the mean of the three vertex values.

\subsection{Mesh equation}\label{sec:mesheq}

Let $\xih_i$ be the vertices of a fixed reference mesh, here the initial uniform mesh, and let
$\bm{\xi}_i$ be the vertices of a computational mesh with the same connectivity. For an element $K$
with vertices numbered 0, 1, 2, let
\begin{equation}\label{eq:edges}
E_K = \bigl(\bm{x}_1-\bm{x}_0,\ \bm{x}_2-\bm{x}_0\bigr), \qquad
\hat E_K = \bigl(\bm{\xi}_1-\bm{\xi}_0,\ \bm{\xi}_2-\bm{\xi}_0\bigr)
\end{equation}
be its edge matrices in the physical and in the computational mesh. The piecewise linear map from
the physical mesh to the computational mesh has the constant Jacobian $\J_K=\hat E_KE_K^{-1}$ on
$K$.

Following~\citep{HuangKamenski2015}, the computational mesh is driven towards a minimiser of the
discrete energy
\begin{equation}\label{eq:energy}
\begin{aligned}
I_h(\bm{\xi}) &= \sum_K |K|\,G(\J_K,\det\J_K,\M_K),\\
G(\J,r,\M) &= \theta\sqrt{\det\M}\,\bigl(\tr(\J\M^{-1}\J^T)\bigr)^{q}
 + (1-2\theta)\,2^{q}\sqrt{\det\M}\,\Bigl(\frac{r}{\sqrt{\det\M}}\Bigr)^{q}.
\end{aligned}
\end{equation}
The first term controls the shape and orientation of the elements and the second their size. We
use $\theta=1/3$ and $q=3/2$ unless stated otherwise.

The mesh equation is the gradient flow of $I_h$ with respect to the computational vertices, with
the physical mesh and the metric held fixed:
\begin{equation}\label{eq:mmpde}
\frac{d\bm{\xi}_i}{dt} = -\frac{P_i}{\tau}\,\frac{\partial I_h}{\partial\bm{\xi}_i}
 = \frac{P_i}{\tau}\sum_{K\subset\omega_i}|K|\,\bm{v}_i^K,
\qquad P_i = \det(\M_i)^{(q-1)/2}.
\end{equation}
The parameter $\tau$ is the response time of the mesh. The velocities $\bm{v}_0^K$, $\bm{v}_1^K$,
$\bm{v}_2^K$ that element $K$ contributes to its three vertices follow from $2\times2$ matrix
algebra on $K$ alone \citep{HuangKamenski2015}:
\begin{equation}\label{eq:localvel}
\begin{pmatrix}(\bm{v}_1^K)^T\\ (\bm{v}_2^K)^T\end{pmatrix}
 = -E_K^{-1}\,\frac{\partial G}{\partial\J}
 - \frac{\partial G}{\partial r}\,\frac{\det\hat E_K}{\det E_K}\,\hat E_K^{-1},
\qquad \bm{v}_0^K = -\bm{v}_1^K-\bm{v}_2^K,
\end{equation}
evaluated at $\J=\J_K$, $r=\det\J_K$ and $\M=\M_K$. For the function $G$ of \eqref{eq:energy},
with the convention $(\partial G/\partial\J)_{kl}=\partial G/\partial\J_{lk}$,
\begin{equation}\label{eq:dG}
\frac{\partial G}{\partial\J} = 2q\theta\sqrt{\det\M}\,\bigl(\tr(\J\M^{-1}\J^T)\bigr)^{q-1}\M^{-1}\J^T,
\qquad
\frac{\partial G}{\partial r} = q(1-2\theta)\,2^{q}\,(\det\M)^{(1-q)/2}\,r^{q-1}.
\end{equation}
Since $\Omega$ is a polygon, the mesh has vertices at its corners, and these are always kept fixed. The other boundary vertices lie on the straight sides of $\Omega$; the normal component of their velocity is removed, so that they slide along their side.

In a time step of length $\dt$, equation \eqref{eq:mmpde} is integrated from $\bm{\xi}=\xih$ over an
interval $\dt$. The new physical position $\bm{x}_i^{n+1}$ of vertex $i$ is then the image of
$\xih_i$ under the piecewise linear map from the new computational mesh to the old physical mesh; we
call this step the map back. This is the $\xi$-formulation of~\citep{HuangKamenski2015}.

\subsection{Organisation of a time step}\label{sec:step}

A time step has two parts (Algorithm~\ref{alg:step}). The mesh module computes new vertex positions
from the current solution, and the flow module then advances the solution with \eqref{eq:ale} on
the mesh that moves linearly from the old positions to the new ones. In mesh refinement the
adaptation can be applied once in several time steps \citep{GiulianiKrivodonova2019}. Here the mesh
module runs at every step, because the mesh velocity enters \eqref{eq:ale}.

The time step is limited by
\begin{equation}\label{eq:cfl}
\dt \le C\,\frac{h_{\min}}{w},
\end{equation}
where $C$ is the CFL number, $h_{\min}$ the smallest altitude of an element, and $w$ the largest
wave speed relative to the mesh. It is chosen from \eqref{eq:cfl} before the mesh has moved, with
the mesh velocity of the previous step, and \eqref{eq:cfl} must hold again on the new mesh with the
new mesh velocity. The new mesh must also be valid: no element may be inverted, and the energy
\eqref{eq:energy} must not have increased. A step that fails either test is repeated from line 3 of
the algorithm; Section~\ref{sec:accept} describes how.

\begin{algorithm}[ht]
\caption{One time step, from $(\bm{x}^n,U^n)$ to $(\bm{x}^{n+1},U^{n+1})$.}\label{alg:step}
\begin{algorithmic}[1]
\State Choose $\dt$ from \eqref{eq:cfl} on the current mesh. \Comment{mesh module}
\State Compute the metric $\M$ from the solution (Section~\ref{sec:metric}).
\State Integrate the mesh equation \eqref{eq:mmpde} over $\dt$.
\State Map back to obtain $\bm{x}^{n+1}$ and set $\dot{\bm{x}}=(\bm{x}^{n+1}-\bm{x}^n)/\dt$.
\State If the new mesh is invalid or \eqref{eq:cfl} is violated, adjust and return to line 3.
\State Advance $U^n$ to $U^{n+1}$ with \eqref{eq:ale}. \Comment{flow module}
\end{algorithmic}
\end{algorithm}

\section{The mesh equation as a problem for the GPU}\label{sec:problem}

This section examines the mesh equation \eqref{eq:mmpde} as a system to be integrated on a GPU: its
form, its stiffness, and the integrators that could be used for it.

\subsection{Structure and stiffness}

The unknown of \eqref{eq:mmpde} is a continuous piecewise linear vector field with one value per
vertex. Its right-hand side is assembled like a finite element residual: each element computes the
contributions \eqref{eq:localvel} to its three vertices, and each vertex sums the contributions of
the elements around it. There are no fluxes, and the only thing it shares with the discretisation
of the flow is the mesh.

The case $\theta=1/2$, $q=1$ shows what kind of system this is. The second term of $G$ vanishes,
$P_i=1$, the energy $I_h$ is quadratic in $\bm{\xi}$, and \eqref{eq:mmpde} becomes the linear
system
\begin{equation}\label{eq:linear}
\frac{d\bm{\xi}}{dt} = -\frac{1}{\tau}\,K_{\M}\,\bm{\xi},
\end{equation}
where $K_{\M}$ is the linear finite element stiffness matrix of the operator
$-\nabla\cdot(\sqrt{\det\M}\,\M^{-1}\nabla\,\cdot\,)$, applied to each component of $\bm{\xi}$. The
mesh equation is thus a diffusion equation for the computational coordinates, with a coefficient
given by the metric. For $\theta=1/3$ and $q=3/2$ it is nonlinear, but each vertex is still coupled
only to its neighbours.

The stiffness of \eqref{eq:linear} can be estimated. In two dimensions the entries of a linear
finite element stiffness matrix depend on the angles of the elements and not on their size. The
coefficient $\sqrt{\det\M}\,\M^{-1}$ has the eigenvalues $(m_1/m_2)^{1/2}$ and $(m_2/m_1)^{1/2}$,
where $m_1$ and $m_2$ are those of $\M$; it depends on the anisotropy of the metric and not on its
magnitude, and with the cap of Section~\ref{sec:metric} it lies between $(1+\Lambda)^{-1/2}$ and
$(1+\Lambda)^{1/2}$. The largest eigenvalue of $K_{\M}/\tau$ is therefore bounded by
\begin{equation}\label{eq:lmax}
\lmax \le \frac{c}{\tau},
\end{equation}
where $c$ depends on the shapes of the elements and on $\Lambda$ but not on the mesh size $h$.

The mesh equation is integrated over one time step of the flow only, so the measure of its
difficulty is the number $n=\dt\,\lmax$. The time step $\dt$ is proportional to $h$. If $\tau$ is
chosen proportional to $h$ as well, \eqref{eq:lmax} gives a bound on $n$ that does not grow as the
mesh is refined. Estimates of this sort vary considerably for nonlinear equations. In such cases, we compute $\lmax$
numerically (Section~\ref{sec:impl}), and the stage counts reported in that section are consistent
with the same behaviour.

\subsection{Choice of integrator}

On a GPU the cost of a time step on meshes of moderate size is governed less by the amount of
arithmetic than by the number of operations that must be executed one after another. We count the
work of an integrator in passes, where a pass is one evaluation of the right-hand side, that is,
element work followed by a sum at each vertex, and in global reductions, sums or extrema over the
whole mesh. Table~\ref{tab:integrators} compares the options for one time step.

There are several ways to implement the mesh equation integration. MMPDElab uses an implicit
solver for stiff systems by default and offers a standard explicit Runge--Kutta method as an option
\citep{Huang2019}. A distributed-memory code that improves mesh quality with the same equation uses
an explicit embedded Runge--Kutta method \citep{LopezShontzHuang2022}. Moving mesh finite volume
methods have used three or five iterations of an explicit or Gauss--Seidel scheme at each time step
\citep{TangTang2003}. We next compare what the two kinds of method would cost on a GPU, starting with an implicit one.

An implicit Euler step solves a linear system with condition number about $1+n$. Conjugate
gradients then need a number of iterations proportional to $\sqrt{n}$, each of which is one pass
and two inner products, and for our nonlinear functional the step must be linearised first. Preconditioners would have to be designed to improve iteration counts, but these can be challenging to make efficient on GPUs.

A Runge--Kutta--Chebyshev method with $s$ stages is stable up to $\dt\,\lmax=\beta(s)$, where
$\beta$ grows with the square of $s$; for the method used here $\beta(s)\approx0.96\,s^2$. With a
safety factor of two this gives $s\approx1.4\sqrt{n}$, the same dependence on $n$ as conjugate
gradients, but a stage is one pass with no inner product, no linear system and no linearisation. The
method is a polynomial in the Jacobian with fixed coefficients, in effect a Chebyshev iteration
without the reductions. It also keeps the meaning of the mesh equation: $\tau$ remains a response
time, and the mesh does not depend on a solver tolerance. For these reasons we integrate explicitly.
The price is that $\lmax$ must be known; we estimate it by power iteration
(Section~\ref{sec:impl}).

\begin{table}[tbp]
\centering\small
\begin{tabular}{@{}p{0.25\textwidth}p{0.24\textwidth}p{0.13\textwidth}p{0.24\textwidth}@{}}
\toprule
Integrator & Passes per time step & Reductions & Remarks\\
\midrule
Explicit Euler & $n$ & none & \\
Runge--Kutta--Chebyshev & $s\approx1.4\sqrt{n}$ & none & needs an estimate of $\lmax$\\
Implicit Euler, conjugate gradients & about $\tfrac12\sqrt{1+n}\,\ln(2/\epsilon)$ &
 two per iteration & needs a linearisation\\
Implicit Euler, fixed number of sweeps & 3--5 & none & mesh lags where the system is stiff;
 Gauss--Seidel needs a vertex colouring\\
Implicit Euler, multigrid & a few per level and cycle & a few & hierarchy can be built once\\
\bottomrule
\end{tabular}
\caption{Integrators for the mesh equation over one time step, with $n=\dt\,\lmax$. For conjugate
gradients $\epsilon$ is the tolerance of the linear solve.}\label{tab:integrators}
\end{table}

We use the first-order Runge--Kutta--Chebyshev method
\citep{vanderHouwenSommeijer1980,VerwerHundsdorferSommeijer1990}. Writing the mesh equation as $d\bm{\xi}/dt=F(\bm{\xi})$ and
$T_j$ for the Chebyshev polynomial of degree $j$, the method with $s$ stages and damping
$\varepsilon$ is
\begin{equation}\label{eq:rkc}
\begin{aligned}
Y_1 &= Y_0 + \frac{\omega_1}{\omega_0}\,\dt\,F(Y_0),\\
Y_j &= \mu_j Y_{j-1} + \nu_j Y_{j-2} + \tilde\mu_j\,\dt\,F(Y_{j-1}), \qquad j=2,\dots,s,
\end{aligned}
\end{equation}
with $\omega_0=1+\varepsilon/s^2$, $\omega_1=T_s(\omega_0)/T_s'(\omega_0)$, $b_j=1/T_j(\omega_0)$,
$\mu_j=2\omega_0b_j/b_{j-1}$, $\nu_j=-b_j/b_{j-2}$ and $\tilde\mu_j=2\omega_1b_j/b_{j-1}$. Its
stability bound is $\beta(s)=(1+\omega_0)/\omega_1$, and we use $\varepsilon=2$. Only two previous
stages are kept.

The choice rests on $n$ being small and independent of the mesh size. If the stage count grew with
$N$, multigrid on the implicit step would become preferable, and the fixed connectivity would allow
its hierarchy to be built once. The stage counts we observed are given in Section~\ref{sec:mesheqimpl}.

\subsection{Independence of the polynomial degree}

The mesh is straight-sided, and the unknowns of the mesh equation are the vertex positions whatever
the degree $p$ of the flow solution. The metric is computed from a quadratic projection of one
component of the solution (Section~\ref{sec:metric}), so its cost does not grow with $p$ either. The
work of the flow solver per element does grow with $p$, through the number of coefficients $N_p$
and the size of the quadrature rules. The share of a time step spent on the mesh therefore falls as
$p$ rises. The measured shares are given in Section~\ref{sec:cost}.

\section{Implementation on the GPU}\label{sec:impl}

This section describes how the method of Section~\ref{sec:method} is carried out on the device. We
give the data layout first, then the pattern by which sums at vertices are computed, and then each
part of a time step in the order of Algorithm~\ref{alg:step}: the metric, the mesh equation, the
map back and the acceptance test.

\subsection{Data layout}\label{sec:layout}

The mesh has $N$ elements and $N_v$ vertices throughout the computation, so every array is
allocated once and is contiguous at all times. Elements and vertices keep the numbers given by the
mesh generator, and the number of an element or vertex is its position in every array.

\begin{figure}[tbp]
\centering
\includegraphics[width=\textwidth]{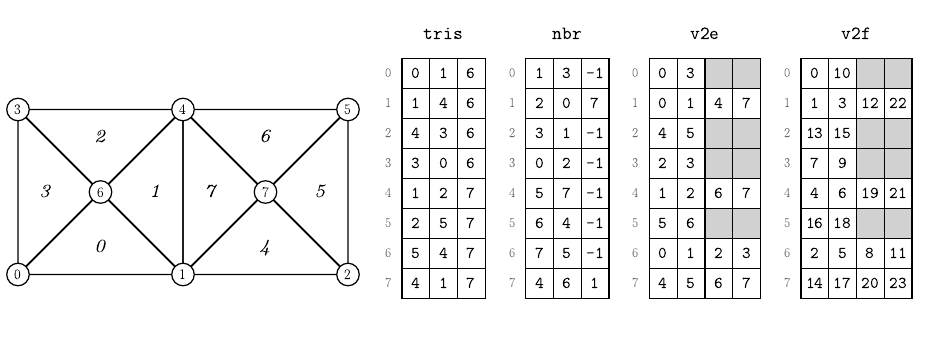}
\caption{The arrays \arr{tris}, \arr{nbr}, \arr{v2e} and \arr{v2f} for a mesh of eight elements.
Elements are numbered in italics and vertices in circles; shaded entries are padding.}\label{fig:layout}
\end{figure}

The solution is stored in the array \arr{c} of size $N\times N_p\times M$
(Section~\ref{sec:flow}), the vertex coordinates in \arr{x} of size $N_v\times2$, and the
reference coordinates $\xih$ of Section~\ref{sec:mesheq} in an array of the same size. The
connectivity is held in integer arrays that are built on the host before the computation and never
modified (Figure~\ref{fig:layout}). The array \arr{tris}, of size $N\times3$, holds the vertices of
each element in counter-clockwise order, and edge $k$ of an element is the edge opposite its vertex
$k$. The arrays \arr{nbr} and \arr{nbr\_edge}, of the same size, hold the element across each edge,
or $-1$ on the boundary, and the local number of that edge in the neighbour.
The surface integrals are evaluated element by element: each element computes the numerical flux on
its three edges from its own coefficients and those of its neighbours, which it reads through
\arr{nbr} and \arr{nbr\_edge}. No list of edges is stored.

Two further arrays serve the sums at vertices of Section~\ref{sec:race}. Row $i$ of \arr{v2e}, of
size $N_v\times m$, lists the elements around vertex $i$, where $m$ is the largest number of
elements meeting at a vertex; rows with fewer elements are padded, and a mask marks the padded
entries. Row $i$ of \arr{v2f}, of the same size, gives for the same elements the position of vertex
$i$ in a list of all element corners, in which corner $j$ of element $n$ has position $3n+j$;
padded entries hold $3N$. In Figure~\ref{fig:layout}, vertex 1 belongs to elements 0, 1, 4 and 7.
It is corner 1 of element 0, corner 0 of elements 1 and 4, and corner 1 of element 7, so row 1 of
\arr{v2f} holds 1, 3, 12 and 22.

Three more arrays indexed by vertex hold the boundary data: a flag for the vertices that are held
fixed and, for the other boundary vertices, the normal and the position of the wall on which they
slide.

\subsection{Race conditions and the vertex pass}\label{sec:race}

\begin{figure}[tbp]
\centering
\includegraphics[width=\textwidth]{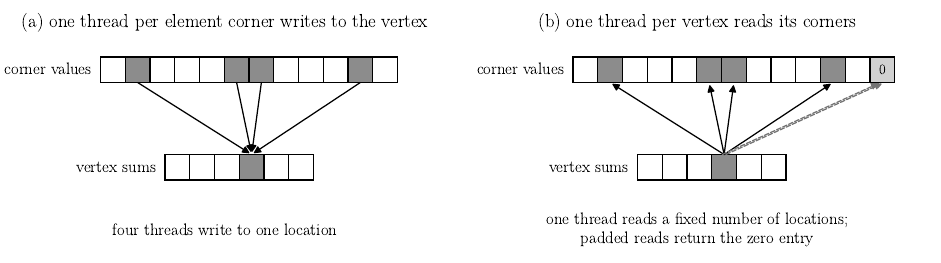}
\caption{Summation of element contributions at a vertex. (a) One thread per element writes to the
vertex, which is a race. (b) One thread per vertex reads its corner contributions through
\arr{v2f}.}\label{fig:gather}
\end{figure}

On a GPU a race condition arises when two threads write to the same memory location. A moving mesh
method meets this in three places. The Hessian at a vertex \eqref{eq:hessian}, the smoothed metric
at a vertex and the velocity of a vertex in the mesh equation \eqref{eq:mmpde} are each a sum of
contributions from the elements around the vertex. If one thread per element computed these
contributions and added each to its vertex, several threads would write to the same vertex
(Figure~\ref{fig:gather}a). A colouring of the mesh, which keeps elements that share a vertex from
being processed at the same time, is a known remedy \citep{GiulianiKrivodonova2019}.

We avoid the race without colouring by splitting each such operation into two passes. In the
element pass, thread $n$ computes the contributions of element $n$ to its three corners and writes
them to positions $3n$, $3n+1$ and $3n+2$ of a corner array of length $3N+1$, whose last entry is
zero. In the vertex pass (Algorithm~\ref{alg:vsum}), thread $i$ reads the $m$ entries of the corner
array listed in row $i$ of \arr{v2f} and writes their sum to position $i$
(Figure~\ref{fig:gather}b). Every thread writes only to its own location. Every vertex thread
performs the same number of reads, and the padded reads return the zero entry, so the pass contains
no branch. The price is that the reads of the vertex pass are not contiguous in memory, and that
on the meshes used here a quarter of them are reads of padding.

\begin{algorithm}[ht]
\caption{Vertex pass.}\label{alg:vsum}
\begin{algorithmic}
\Procedure{vertex\_sum}{\arr{corner}, \arr{v2f}, \arr{out}}
\State $i\gets$ thread index
\State $a\gets0$
\For{$j=0,\dots,m-1$}
\State $a\gets a+\arr{corner}[\arr{v2f}[i][j]]$
\EndFor
\State $\arr{out}[i]\gets a$
\EndProcedure
\end{algorithmic}
\end{algorithm}

\subsection{Flow solver}\label{sec:flowimpl}

The flow solver follows the same rule. One thread per element evaluates the right-hand side of
\eqref{eq:ale}: the volume integral, and the surface integral over its three edges, for which it
reads the coefficients of its neighbours through \arr{nbr} and \arr{nbr\_edge}. No thread writes
outside its own element, so there is no race and the edges need no colouring. The cost is that the
numerical flux on each interior edge is computed twice, once from each side. The two values agree
to round-off.

Since the vertices move, the element areas and the gradients of the basis functions are recomputed
from \arr{x} at each Runge--Kutta stage, and no geometric data are stored.

The limiters act element by element. The vertex-based limiter also needs the largest and smallest
element mean around each vertex. In the present code these are obtained by a scatter, in which each
element corner updates the maximum and minimum at its vertex. This is the one operation in which
several contributions are written to one location; it could be replaced by a vertex pass with a
maximum in place of the sum.

\subsection{Metric}\label{sec:metricimpl}

The metric of Section~\ref{sec:metric} is computed by a sequence of element and vertex passes
(Algorithm~\ref{alg:metric}). The component $q$ is first projected onto the quadratics on each
element (line 2). The element pass of line 3 computes the three corner contributions to
\eqref{eq:hessian}; its jump term requires the nodal values of the neighbours, which each thread
reads through \arr{nbr} and \arr{nbr\_edge}. A vertex pass sums these contributions, divides by
$|\omega_i|/3$ and symmetrises the result (line 4). The eigenvalues and eigenvectors of the
symmetric $2\times2$ matrix $H_i$ are then computed in closed form, which gives $|H_i|$ (line 5)
and, once $\alpha$ is known (line 6), the metric (line 7). Each smoothing sweep is an element pass
followed by a vertex pass (lines 8 to 11).

\begin{algorithm}[ht]
\caption{Metric tensor.}\label{alg:metric}
\begin{algorithmic}[1]
\Procedure{metric}{\arr{c}, \arr{x}}
\State $q_K\gets$ projection of $q$ onto the quadratics on each element \Comment{element pass}
\State $C\gets$ contributions of each element to \eqref{eq:hessian} at its three corners
 \Comment{element pass}
\State $H_i\gets\textsc{vertex\_sum}(C)\,/\,(|\omega_i|/3)$;\quad $H_i\gets\tfrac12(H_i+H_i^T)$
 \Comment{vertex pass}
\State $|H_i|\gets$ $H_i$ with its eigenvalues replaced by their absolute values \Comment{vertex pass}
\State $\alpha\gets\textsc{alpha}(\bar H,\ \arr{areas})$ \Comment{Algorithm~\ref{alg:alpha}}
\State $\M_i\gets$ \eqref{eq:metric}, with the eigenvalues of $|H_i|$ capped at $\Lambda\alpha$
 \Comment{vertex pass}
\For{two sweeps}
\State $\M_K\gets$ mean of the three vertex values \Comment{element pass}
\State $\M_i\gets$ area-weighted mean of $\M_K$ over $\omega_i$ \Comment{vertex pass}
\EndFor
\State $\M_K\gets$ mean of the three vertex values \Comment{element pass}
\EndProcedure
\end{algorithmic}
\end{algorithm}

The computation of $\alpha$, from \eqref{eq:alpha} and \eqref{eq:alphamin}, is the only step that
involves the whole mesh (Algorithm~\ref{alg:alpha}). Equation \eqref{eq:alpha} is a scalar equation
$f(\alpha)=0$ in which $f$ is a sum over all elements. A bisection would need one reduction over
the mesh per iteration, each waiting for the one before. We evaluate $f$ at 64 trial values, spaced
logarithmically, in a single pass in which each element thread computes its 64 terms, followed by
64 reductions that do not depend on one another. We take the smallest trial value with $f\ge0$ and
apply three Newton steps, each a pair of reductions. In a test on a perturbed mesh the result
agreed with a bisection of 80 steps to a relative difference of $4\times10^{-16}$.

\begin{algorithm}[ht]
\caption{Regularisation $\alpha$ of the metric.}\label{alg:alpha}
\begin{algorithmic}[1]
\Procedure{alpha}{$\bar H$, \arr{areas}}
\State $\lambda\gets$ largest eigenvalue of $\bar H_K$ over the mesh \Comment{one reduction}
\State $a_q\gets\lambda\,10^{e_q}$, $q=1,\dots,64$, with $e_q$ equally spaced from $-12$ to
 $\log_{10}3$
\State $f_q\gets\sum_K|K|\det(a_qI+\bar H_K)^{1/3}-2\sum_K|K|\det(\bar H_K)^{1/3}$
 \Comment{64 reductions in one pass}
\State $\alpha\gets$ smallest $a_q$ with $f_q\ge0$
\For{three iterations}
\State $\alpha\gets\alpha-f(\alpha)/f'(\alpha)$ \Comment{two reductions}
\EndFor
\State $\alpha\gets$ the larger of $\alpha$ and the bounds \eqref{eq:alphamin}
\EndProcedure
\end{algorithmic}
\end{algorithm}

\subsection{Mesh equation}\label{sec:mesheqimpl}

One evaluation of the right-hand side $F$ of the mesh equation is an element pass followed by a
vertex pass. The element thread forms the Jacobian $\J_K$ from the current computational
coordinates of its three vertices, evaluates \eqref{eq:localvel} and \eqref{eq:dG}, and writes the
three corner contributions; all of this is $2\times2$ matrix algebra written out in scalar form.
Quantities that do not change during the integration, namely the inverse edge matrix of the
physical element, the inverse of $\M_K$ and powers of its determinant, are computed once per time
step and stored as one array per scalar.

The number of stages is a result of the computation, so the stages are executed in a loop whose
length is decided on the device (Algorithm~\ref{alg:integrate}). Such a loop has a fixed cost per
iteration. We place eight stages in the body of the loop and round $s$ up to the next number of the
form $8k+1$, unless a single stage suffices. The coefficients $\mu_j$, $\nu_j$ and $\tilde\mu_j$
are computed from $j$ and $s$ inside the loop.

The stage count depends on $\lmax$, which we estimate by 20 steps of power iteration on the
Jacobian of $F$. The Jacobian is never formed: its product with a vector is obtained by
forward-mode differentiation of the two passes that evaluate $F$, and has the same access pattern
as $F$ itself. The estimate is refreshed every 20 time steps and when a mesh step produces an
invalid mesh. In the computations of Section~\ref{sec:examples} this gave either one stage or
nine.

\begin{algorithm}[ht]
\caption{Integration of the mesh equation over one time step.}\label{alg:integrate}
\begin{algorithmic}[1]
\Procedure{integrate}{$\xih$, $\dt$, $\lmax$}
\State $s\gets1$ if $\beta(1)\ge2\,\dt\,\lmax$, otherwise the smallest number of the form $8k+1$
 with $\beta(s)\ge2\,\dt\,\lmax$
\State $Y_0\gets\xih$;\quad $Y_1\gets Y_0+(\omega_1/\omega_0)\,\dt\,F(Y_0)$
\For{$i=0,\dots,k-1$} \Comment{loop on the device}
\For{$j=8i+2,\dots,8i+9$} \Comment{unrolled}
\State $Y_j\gets\mu_jY_{j-1}+\nu_jY_{j-2}+\tilde\mu_j\,\dt\,F(Y_{j-1})$
\EndFor
\EndFor
\State \Return $Y_s$
\EndProcedure
\end{algorithmic}
\end{algorithm}

\subsection{Map back}\label{sec:mapback}

\begin{figure}[tbp]
\centering
\includegraphics[width=0.5\textwidth]{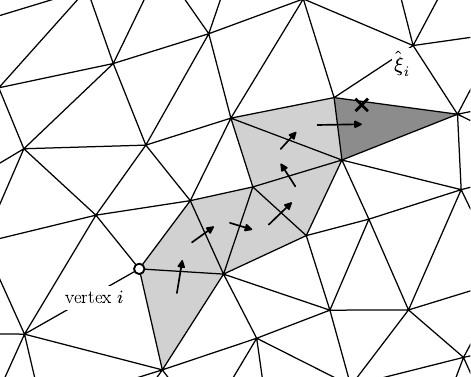}
\caption{Map back: walk of vertex $i$ from an element of its patch to the element that contains its
reference position $\xih_i$.}\label{fig:walk}
\end{figure}

After the integration, vertex $i$ must find the element of the new computational mesh that contains
its reference position $\xih_i$; its new physical position is interpolated in that element. This is
a point location problem for $N_v$ points at once. Because the mesh has moved over one time step
only, the element sought is near the vertex, and we use a walk (Figure~\ref{fig:walk},
Algorithm~\ref{alg:mapback}).

One thread per vertex computes the barycentric coordinates of $\xih_i$ in the $m$ elements listed
in row $i$ of \arr{v2e} and starts in the one whose smallest coordinate is largest (line 3). While
the smallest coordinate is negative, the thread moves to the neighbour across the edge opposite the
most negative coordinate, which it finds in \arr{nbr} (lines 5 to 9). All vertices walk together:
one iteration of the loop advances every vertex that has not yet arrived, and a reduction tests
whether any vertex moved. The loop ends when none did, so its length is that of the longest walk on
the mesh; we cap it at 512 iterations.

The new position is interpolated with the barycentric coordinates from the old positions of the
three vertices of the element found (line 12). A vertex whose walk was stopped at the boundary
still has a negative coordinate; negative coordinates are set to zero and the three rescaled to
sum to one (line 11). The vertices at the corners of $\Omega$ are kept fixed, and the other boundary
vertices are projected back onto their side. The new mesh is checked for validity afterwards
(Section~\ref{sec:accept}).

\begin{algorithm}[ht]
\caption{Map back.}\label{alg:mapback}
\begin{algorithmic}[1]
\Procedure{map\_back}{$\bm{\xi}$, $\xih$, \arr{x}, \arr{tris}, \arr{nbr}, \arr{v2e}}
\State $i\gets$ thread index
\State $K\gets$ element in $\arr{v2e}[i]$ with the largest smallest barycentric coordinate of
 $\xih_i$
\Repeat \Comment{all threads together}
\State $(\ell_0,\ell_1,\ell_2)\gets$ barycentric coordinates of $\xih_i$ in element $K$ of the mesh
 $\bm{\xi}$
\State $k\gets\arg\min_j\ell_j$
\If{$\ell_k<0$ and $\arr{nbr}[K][k]\ge0$}
\State $K\gets\arr{nbr}[K][k]$
\EndIf
\Until{no thread has moved, or 512 iterations}
\State $\ell_j\gets\max(\ell_j,0)$;\quad $\ell_j\gets\ell_j/(\ell_0+\ell_1+\ell_2)$
\State $\arr{x}_{\mathrm{new}}[i]\gets\sum_j\ell_j\,\arr{x}[\arr{tris}[K][j]]$
\EndProcedure
\end{algorithmic}
\end{algorithm}

\subsection{Acceptance of a step and the time loop}\label{sec:accept}

Algorithm~\ref{alg:accept} gives the mesh step in the form in which it is executed. The time step is
first set to 0.95 times the bound \eqref{eq:cfl} on the current mesh, with the mesh velocity of the
previous step (line 2). After the integration and the map back, the trial step is tested (lines 7
to 11). If the new computational or physical mesh contains an inverted element, or the energy
\eqref{eq:energy} has increased, the estimate of $\lmax$ was too small for the current mesh: it is
refreshed if it was not computed in this step, and otherwise the time step is halved. If the mesh
is valid but \eqref{eq:cfl} is violated on the new mesh with the new mesh velocity, the time step
is set to 0.95 times the bound just computed. In either case only the integration, the map back and
the tests are repeated; the metric is not recomputed. The computation stops if 16 attempts fail.
The tests are reductions over the elements: the smallest element area in each of the two meshes,
the sum of the element energies, and the bound \eqref{eq:cfl}.

A time step thus contains three loops whose lengths depend on the data: the acceptance loop, the
loop over groups of stages, and the walk. If they were controlled from the host, every iteration
would require the transfer of a flag from the device. The whole time loop, with these three loops
inside it, therefore runs on the device. Counters such as the number of stages, the number of
attempts and the number of limited elements are written at each step to arrays of fixed length on
the device, and control returns to the host only every few thousand time steps, to copy these
counters and, when required, the solution.

\begin{algorithm}[ht]
\caption{Mesh step with acceptance test.}\label{alg:accept}
\begin{algorithmic}[1]
\Procedure{mesh\_step}{$\bm{x}^n$, $U^n$}
\State $\dt\gets0.95$ times the bound \eqref{eq:cfl} on the current mesh with the previous mesh
 velocity
\State compute the metric (Algorithm~\ref{alg:metric}); refresh $\lmax$ if 20 steps have passed
\Repeat
\State integrate the mesh equation over $\dt$ (Algorithm~\ref{alg:integrate}); map back
 (Algorithm~\ref{alg:mapback})
\State $\dot{\bm{x}}\gets(\bm{x}^{n+1}-\bm{x}^n)/\dt$
\If{the mesh is invalid}
\State refresh $\lmax$ if it is not fresh, otherwise $\dt\gets\dt/2$
\ElsIf{\eqref{eq:cfl} is violated}
\State $\dt\gets0.95$ times the new bound
\EndIf
\Until{the mesh is valid and \eqref{eq:cfl} holds, or 16 attempts have been made}
\EndProcedure
\end{algorithmic}
\end{algorithm}

\subsection{Memory}\label{sec:memory}

The arrays that persist between time steps are the solution, the vertex coordinates, and the index
and boundary arrays of Section~\ref{sec:layout}. For $p=1$ they take about 240 bytes per element in
the present code, of which 96 are the solution. A quarter of the entries of \arr{v2e} and \arr{v2f}
are padding, since $m=8$ on the meshes used here and a vertex has six elements around it on
average. The intermediate arrays of the Runge--Kutta stages and of the mesh step come in addition,
and we have not measured the peak memory.

\section{Numerical examples}\label{sec:examples}

	Computations in this section were run in double precision on a single GPU, implemented in NVIDIA CUDA C (CUDA version 12.9). Initially, we assume there is a given meshing of $\Omega$.   For problems with an initial condition, the original mesh is adapted to it. During time integration, we adapt the mesh during the computation. If there is no initial condition, a uniform meshing of $\Omega$ is used.

Table~\ref{tab:settings} lists the parameters of the mesh movement in the three flow examples. The
response time $\tau$ is fixed for the smooth problem and proportional to the mesh size $h=1/n$ for
the problems with shocks.

\begin{table}[tbp]
\centering
\begin{tabular}{@{}llll@{}}
\toprule
 & Vortex & Riemann problem & Double Mach reflection\\
\midrule
Degree $p$ & 1, 2, 3 & 1 & 1\\
CFL number $C$ & 0.2, 0.1, 0.07 & 0.15 & 0.3\\
Response time $\tau$ & $10^{-2}$ & $h/40$ & $h/40$\\
Cap $\Lambda$ & 1000 & 1000 & 100\\
\bottomrule
\end{tabular}
\caption{Parameters of the three flow examples.}\label{tab:settings}
\end{table}

\subsection{Adaptation to a prescribed function}\label{sec:static}

We first test the mesh movement by itself, with no flow solver attached. The function to which the
mesh adapts is then given exactly, so that the metric, the mesh equation and the map back can be
verified separately from the flow computation. The test is Example~4.1
of~\cite{HuangKamenskiRussell2015}: a mesh on the unit square is adapted to
\[
u(x,y) = \tanh\bigl(-30\,[\,y-\tfrac12-\tfrac14\sin2\pi x\,]\bigr),
\]
which has a steep front along a sine curve. Lines 2 to 4 of Algorithm~\ref{alg:step} are repeated
with $u$ in place of the flow solution. We take $q=2$ and $\theta=1/3$ as
in~\cite{HuangKamenskiRussell2015}, and $\tau=1$. We report the $L^2$ error of the linear interpolant of $u$ and the equidistribution measure
of~\cite{HuangKamenskiRussell2015}. For an element $K$ let $\hat K$ be the corresponding element of
the reference mesh, and let $\sigma=\sum_K|K|\det(\M_K)^{1/2}$. The measure is
\begin{equation}\label{eq:qeq}
Q_{eq} = \Bigl(\frac1N\sum_K q_K^2\Bigr)^{1/2}, \qquad
q_K = \frac{|K|\det(\M_K)^{1/2}}{|\hat K|}\,\frac{|\Omega|}{\sigma}.
\end{equation}
It equals one when the area of every element, measured in the metric, is the same fraction of the
total, and it grows as the element sizes depart from the metric.

\begin{figure}[tbp]
\centering
\includegraphics[width=\textwidth]{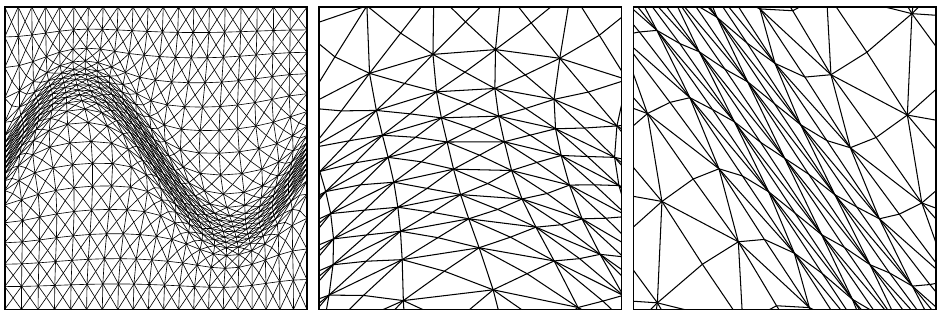}
\caption{Mesh adapted to the prescribed function, $N=1600$. Left: the unit square. Centre and right:
enlargements near a crest of the front and at its midpoint.}\label{fig:static}
\end{figure}

Figure~\ref{fig:static} shows the mesh for $N=1600$. The elements are concentrated on the front and
stretched along it, and their size varies smoothly away from it.

Table~\ref{tab:static} gives the results of two computations. In the first we use the exact
Hessian of $u$ in \eqref{eq:metric}, with $\alpha$ from \eqref{eq:alpha} alone and without cap or
smoothing, and integrate the mesh equation to $10\tau$ as in~\cite{HuangKamenski2015}. The results
agree well with those of~\cite{HuangKamenskiRussell2015}: the error is within 15\% of theirs at
every $N$, and $Q_{eq}$ increases with $N$ in the same way. In the second computation we use the metric of
Section~\ref{sec:metric} unchanged, with $u$ replaced on each element by its $L^2$ projection onto
quadratic polynomials, and iterate until no vertex moves by more than $10^{-4}$ of its local mesh
size. Then $Q_{eq}$ stays between 1.027 and 1.028 for all $N$, and the error decreases in
proportion to $N^{-1}$.

\begin{table}[tbp]
\centering
\begin{tabular}{@{}rcccc@{}}
\toprule
 & \multicolumn{2}{c}{exact Hessian, after $10\tau$} &
 \multicolumn{2}{c}{metric of Section~\ref{sec:metric}, converged}\\
$N$ & $Q_{eq}$ & error & $Q_{eq}$ & error\\
\midrule
784 & 1.028 & $1.06\times10^{-2}$ & 1.027 & $1.16\times10^{-2}$\\
3,136 & 1.053 & $2.73\times10^{-3}$ & 1.027 & $2.58\times10^{-3}$\\
12,996 & 1.134 & $8.97\times10^{-4}$ & 1.028 & $6.00\times10^{-4}$\\
51,076 & 1.249 & $3.85\times10^{-4}$ & 1.028 & $1.51\times10^{-4}$\\
102,400 & 1.318 & $2.62\times10^{-4}$ & 1.028 & $7.53\times10^{-5}$\\
\bottomrule
\end{tabular}
\caption{Adaptation to a prescribed function: equidistribution measure $Q_{eq}$ and $L^2$
interpolation error.}\label{tab:static}
\end{table}

\subsection{Isentropic vortex}\label{sec:vortex}

The first flow example is the isentropic vortex in the set-up of~\cite{GiulianiKrivodonova2019}.
A smooth vortex is carried in the $y$ direction with unit speed across $[-10,10]^2$, the exact
solution supplies the boundary values, and the final time is $T=2$. Since the solution is smooth,
the example shows whether the order of accuracy of the flow solver is kept on a moving mesh. The
mesh is first adapted to the initial density by the procedure of Section~\ref{sec:static}. The
computation is carried out on the unit square, with lengths and time scaled by 20, and the value of
$\tau$ in Table~\ref{tab:settings} refers to the scaled problem.

\begin{figure}[tbp]
\centering
\includegraphics{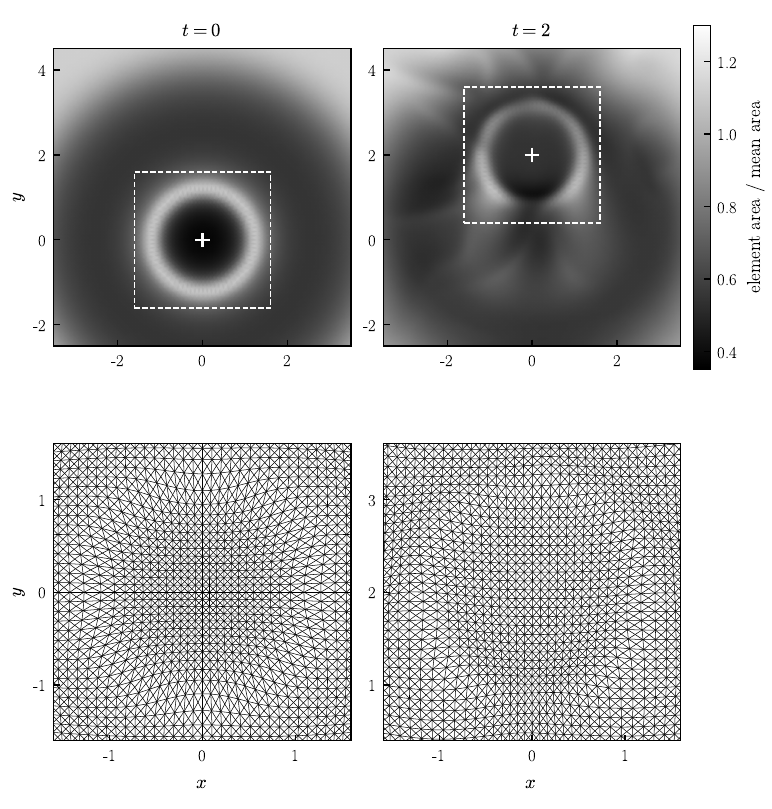}
\caption{Isentropic vortex, $p=1$, $N=102{,}400$, at the initial and at the final time. Top: area of
the elements relative to the mean; the cross marks the centre of the vortex. Bottom: the mesh in the
region marked by the dashed square.}\label{fig:vortexmesh}
\end{figure}

Table~\ref{tab:vortex} gives the $L^2$ error of the density on moving meshes and on uniform meshes
with the same number of elements. The order observed on the moving mesh is 1.9, 3.1 and 3.8 for
$p=1$, 2 and 3, against 2.0, 3.0 and 4.0 on the uniform mesh, and the error on the moving mesh is
the smaller of the two in every case. Figure~\ref{fig:vortexmesh} shows the mesh for $p=1$ and
$N=102{,}400$ at the initial and at the final time. The smallest elements stay at the centre of the
vortex as it moves, and behind it the mesh has not yet returned to its uniform size.

The order depends on the response time. With $\tau$ proportional to $h$, as used below for the
problems with shocks, the order for $p=2$ fell to 2.0 between the two finest meshes.

\begin{table}[tbp]
\centering\small
\begin{tabular}{@{}rcccccc@{}}
\toprule
 & \multicolumn{2}{c}{$p=1$} & \multicolumn{2}{c}{$p=2$} & \multicolumn{2}{c}{$p=3$}\\
$N$ & moving & uniform & moving & uniform & moving & uniform\\
\midrule
30,276 & $9.46\times10^{-4}$ & $1.47\times10^{-3}$ & $6.91\times10^{-5}$ & $7.59\times10^{-5}$ &
 $8.63\times10^{-7}$ & $1.29\times10^{-6}$\\
102,400 & $2.92\times10^{-4}$ & $4.31\times10^{-4}$ & $1.13\times10^{-5}$ & $1.20\times10^{-5}$ &
 $7.51\times10^{-8}$ & $1.12\times10^{-7}$\\
409,600 & $7.65\times10^{-5}$ & $1.07\times10^{-4}$ & $1.34\times10^{-6}$ & $1.49\times10^{-6}$ &
 $5.24\times10^{-9}$ & $6.90\times10^{-9}$\\
order & 1.9 & 2.0 & 3.1 & 3.0 & 3.8 & 4.0\\
\bottomrule
\end{tabular}
\caption{Isentropic vortex: $L^2$ error of the density at $T=2$. The order is computed from the two
finest meshes.}\label{tab:vortex}
\end{table}

\subsection{A two-dimensional Riemann problem}\label{sec:rp}

The second flow example is a two-dimensional Riemann problem with four shocks, Configuration~4
of~\cite{SchulzRinneCollinsGlaz1993,LaxLiu1998}, with the data of~\cite{TangTang2003}. The domain is
$[0,1]^2$ and the initial state is constant in each quadrant:
\[
(\rho,u,v,p) =
\begin{cases}
(1.1,\,0,\,0,\,1.1), & x>0.5,\ y>0.5,\\
(0.5065,\,0.8939,\,0,\,0.35), & x<0.5,\ y>0.5,\\
(1.1,\,0.8939,\,0.8939,\,1.1), & x<0.5,\ y<0.5,\\
(0.5065,\,0,\,0.8939,\,0.35), & x>0.5,\ y<0.5.
\end{cases}
\]
The four shocks interact near the centre and form an oval region bounded by two curved shocks, with
a slip line along its long axis. Away from the interaction the shocks remain plane, and by the
Rankine--Hugoniot conditions they meet the boundary at 0.3093 and 0.9142 at the final time
$T=0.25$. The exact plane-wave states are imposed on the boundary. A moving mesh computation of this
problem is given in~\cite{TangTang2003}.

Table~\ref{tab:rp} lists, for uniform and moving meshes with $p=1$, the thickness of the plane
shocks and the largest error in their position. The thickness is the distance over which the
density rises from 10\% to 90\% of the jump. With 40,000 and 160,000 elements the shocks on the
moving mesh are 11 and 9 times thinner than on the uniform mesh, and the moving mesh with 10,000
elements has thinner shocks than the uniform mesh with 640,000. At equal number of elements the
position error is also smaller on the moving mesh. The moving mesh takes many more time steps,
because its smallest elements are much smaller.

\begin{table}[tbp]
\centering
\begin{tabular}{@{}lrrrrr@{}}
\toprule
mesh & $n$ & elements & time steps & shock thickness & position error\\
\midrule
uniform & 100 & 40,000 & 867 & 0.0100 & 0.0023\\
uniform & 200 & 160,000 & 1,783 & 0.0050 & 0.0008\\
uniform & 400 & 640,000 & 3,605 & 0.0025 & 0.0005\\
uniform & 800 & 2,560,000 & 7,251 & 0.00125 & 0.0003\\
moving & 50 & 10,000 & 37,201 & 0.0014 & 0.0006\\
moving & 100 & 40,000 & 104,603 & 0.00094 & 0.0004\\
moving & 200 & 160,000 & 264,303 & 0.0006 & 0.0002\\
moving & 296 & 350,464 & 421,265 & 0.00032 & 0.00005\\
\bottomrule
\end{tabular}
\caption{Riemann problem at $T=0.25$, $p=1$. Shock thickness is the 10\%--90\% width of the plane
shocks; position error is the largest of the four against the exact positions.}\label{tab:rp}
\end{table}

\begin{figure}[tbp]
\centering
\includegraphics{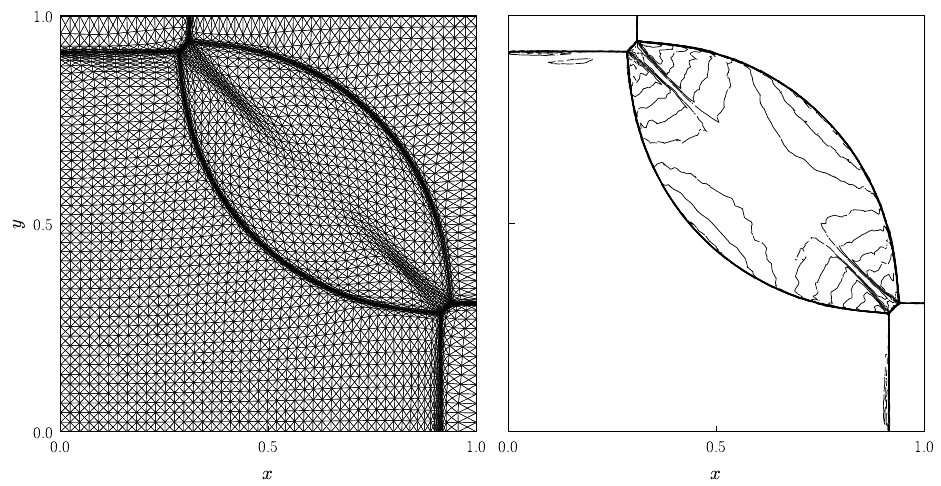}
\caption{Riemann problem at $T=0.25$, $p=1$, moving mesh of 10,000 elements. Left: the mesh. Right:
thirty contours of the density.}\label{fig:rp10k}
\end{figure}

Figure~\ref{fig:rp10k} shows the moving mesh and the density for 10,000 elements. The mesh
concentrates on the two curved shocks and the four plane shocks, and the density contours agree with
those of the moving mesh computation in~\cite{TangTang2003} and of the high-order computation on a
uniform grid in~\cite{JungNguyen2018}.

Across the slip line the pressure is continuous and the tangential velocity jumps. Such a line is
unstable in an inviscid flow, and whether it rolls up in a computation depends on the dissipation
of the scheme; it is rolled up in the computations
of~\cite{ZanottiEtAl2015,JungNguyen2018,LiZhong2021,ChuEtAl2026}, which have high resolution on the
line. We observe the same. On moving meshes the line is kinked with 40,000 elements and rolled up
with 160,000 and with 350,464, and the mesh follows each vortex (Figure~\ref{fig:rp_slip}). On
the uniform mesh small ripples appear with 2,560,000 elements, so the mesh motion is not needed to
produce them.

\begin{figure}[tbp]
\centering
\includegraphics{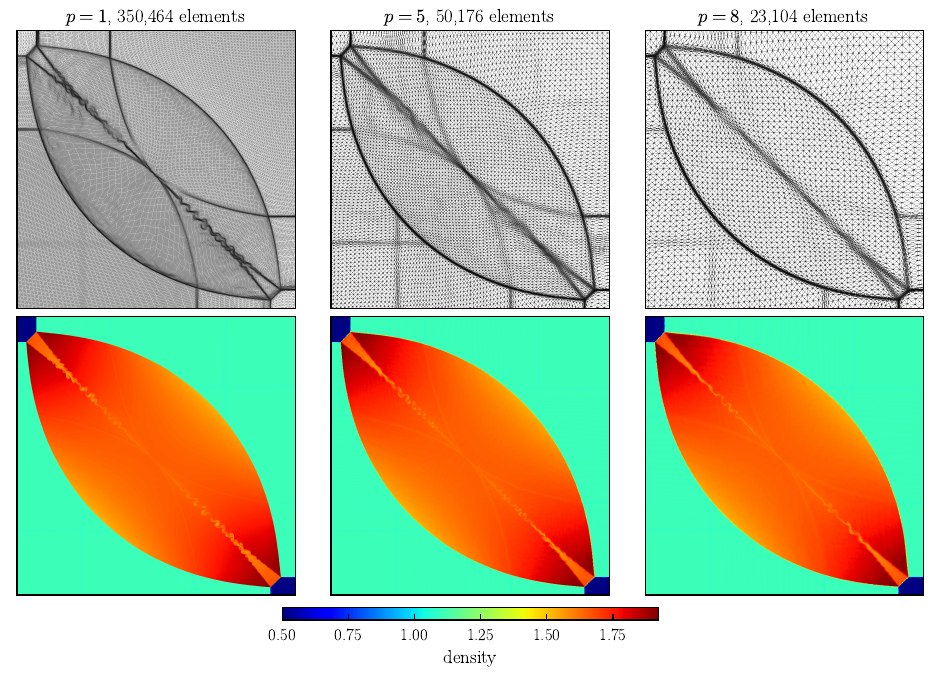}
\caption{Riemann problem at $T=0.25$ with $1.05\times10^6$ unknowns per variable and $p=1$, 5 and
8. Top: the moving meshes. Bottom: the density.}\label{fig:rp_oval}
\end{figure}

\begin{figure}[tbp]
\centering
\includegraphics{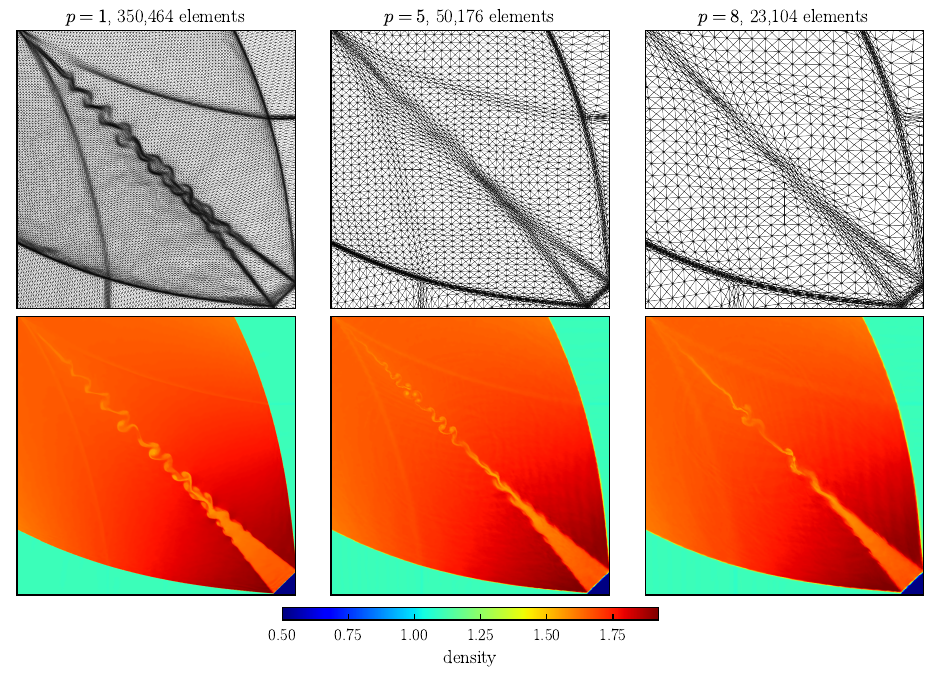}
\caption{The computations of Figure~\ref{fig:rp_oval} at the lower right end of the slip line. Top:
the moving meshes. Bottom: the density.}\label{fig:rp_slip}
\end{figure}

The mesh movement was also run unchanged with $p=5$ on 50,176 elements and with $p=8$ on 23,104,
which have the same number of unknowns, $1.05\times10^6$ per variable, as $p=1$ on 350,464
(Figures~\ref{fig:rp_oval} and~\ref{fig:rp_slip}). Both locate the plane shocks to within $4\times10^{-4}$; their shocks
are 3.5 and 4.6 times thicker than with $p=1$ on the finer mesh.

\subsection{Double Mach reflection}\label{sec:dmr}

\begin{figure}[tbp]
\centering
\includegraphics{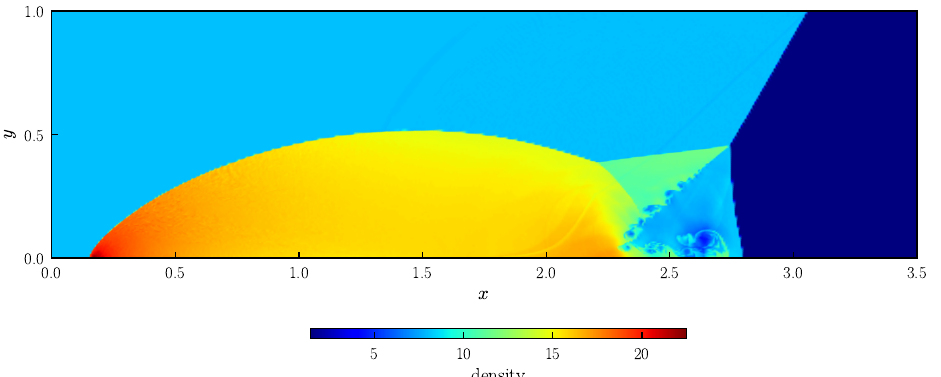}
\caption{Double Mach reflection at $T=0.2$, $p=1$, moving mesh of 3,670,016 elements. Top: the mesh,
of which every eighth line through the corners of the cells is drawn. Bottom: the
density.}\label{fig:dmr_domain}
\end{figure}

The third flow example is the double Mach reflection~\cite{WoodwardColella1984} in the set-up
of~\cite{GiulianiKrivodonova2019}: a Mach 10 shock inclined at $60^\circ$ to a reflecting wall on
the domain $[0,3.5]\times[0,1]$, computed to $T=0.2$. The mesh has $N=14\,n^2$ triangles with
$h=1/n$. Figure~\ref{fig:dmr_domain} shows the mesh and the density on 3,670,016 elements. The mesh
concentrates on the incident shock, the two reflected shocks, the Mach stem and the slip line.

Table~\ref{tab:dmr} gives the quantities that can be checked. Above the triple point the incident
shock is undisturbed and its exact position is $x=1/6+(y+20t)/\sqrt3$; the error of the computed
position decreases from $1.9\times10^{-3}$ to $6\times10^{-4}$ over the three meshes. The positions
of the primary triple point and of the Mach stem change in the third digit between the two finest
meshes, and they agree with those of the moving mesh computation in~\cite{LuoHuangQiu2019}.

\begin{table}[tbp]
\centering
\begin{tabular}{@{}rccc@{}}
\toprule
elements & incident shock error & triple point & Mach stem at $y=0.2$\\
\midrule
229,376 & 0.0019 & (2.736, 0.447) & 2.7583\\
917,504 & 0.0011 & (2.738, 0.451) & 2.7594\\
3,670,016 & 0.0006 & (2.739, 0.451) & 2.7597\\
\bottomrule
\end{tabular}
\caption{Double Mach reflection on moving meshes at $T=0.2$, $p=1$: error in the position of the
incident shock, and positions of the primary triple point and of the Mach stem.}\label{tab:dmr}
\end{table}

\begin{figure}[tbp]
\centering
\includegraphics{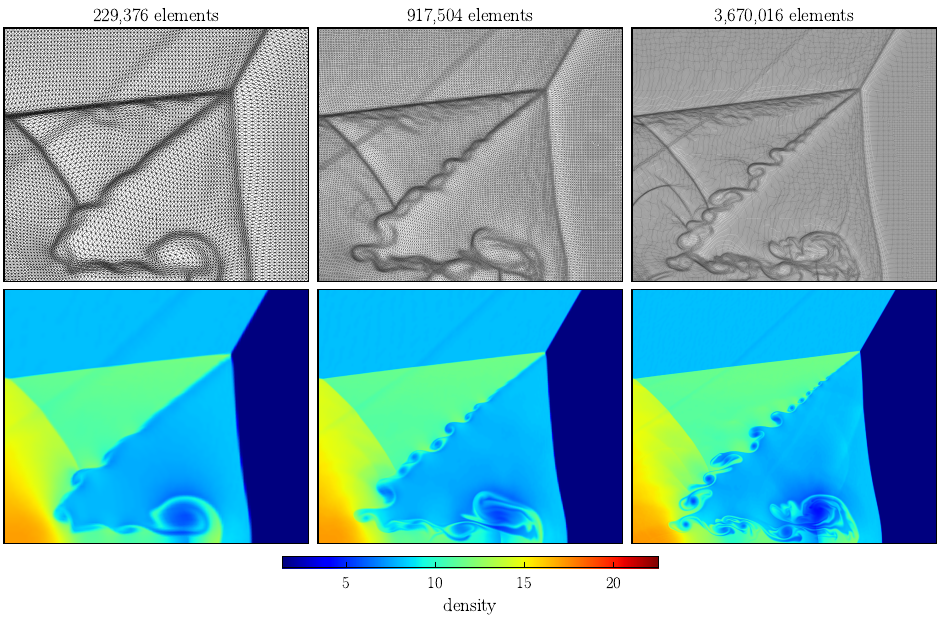}
\caption{Double Mach reflection at $T=0.2$, $p=1$, in the region of the slip line, on three moving
meshes. Top: the meshes, drawn through the corners of the cells. Bottom: the
density.}\label{fig:dmr_zoom}
\end{figure}

As in the Riemann problem, the slip line is unstable and the vortices on it are controlled by the
dissipation of the scheme; the amount of roll-up is often used as a qualitative measure of that
dissipation~\cite{Kemm2014,VevekZangNew2018,DumbserEtAl2014}. Figure~\ref{fig:dmr_zoom} shows the
three computations in the region of the slip line. On 229,376 elements the slip line is nearly
straight and the wall jet ends in a single vortex. On 917,504 the slip line carries small vortices,
and on 3,670,016 it is a chain of vortices that grow towards the wall, as in the high-order
computations of~\cite{DumbserEtAl2014}. In each case the mesh follows the vortices.

\section{Performance}\label{sec:perf}

\subsection{Cost of the mesh movement within a time step}\label{sec:cost}

Table~\ref{tab:cost} gives the cost of a time step for the vortex of Section~\ref{sec:vortex} and
the share of it spent on the mesh movement, that is, on lines 2 to 5 of Algorithm~\ref{alg:step}.
The mesh has only its vertices as unknowns, whatever the degree of the flow solution, so the time
spent on it is nearly independent of $p$: 0.4--0.5~ms on 30,276 elements and 2.3--2.6~ms on
409,600. Its share of the time step therefore falls as the degree rises, from about one half at
$p=1$ to between one tenth and one fifth at $p=3$.

\begin{table}[tbp]
\centering
\begin{tabular}{@{}lccc@{}}
\toprule
 & $p=1$ & $p=2$ & $p=3$\\
\midrule
$N=30{,}276$: time step, ms & 0.89 & 1.09 & 2.22\\
\quad share of mesh movement & 59\% & 38\% & 20\%\\
$N=409{,}600$: time step, ms & 5.55 & 9.73 & 25.9\\
\quad share of mesh movement & 47\% & 24\% & 9\%\\
\bottomrule
\end{tabular}
\caption{Isentropic vortex on one H200: cost of a time step and share spent on the mesh movement.}\label{tab:cost}
\end{table}

\subsection{Problems with shocks}

Table~\ref{tab:runs} lists the computations with shocks of Section~\ref{sec:examples}. For the
double Mach reflection the mesh movement takes 40--42\% of a time step on all three meshes, close to
the share for the vortex at $p=1$. The cost of a time step per element is nearly constant from
$1.6\times10^5$ to $3.7\times10^6$ elements, at about 20~ns for both problems, so the time per step
grows in proportion to $N$. On smaller meshes it is higher, because a time step consists of a fixed
number of passes and each pass has a cost that does not depend on the size of the arrays.

\begin{table}[tbp]
\centering
\begin{tabular}{@{}lrrrrr@{}}
\toprule
 & elements & time steps & ms per step & ns per element & mesh share\\
\midrule
Riemann problem & 10,000 & 37,201 & 1.26 & 126 & \\
 & 40,000 & 104,603 & 1.58 & 40 & \\
 & 160,000 & 264,303 & 3.39 & 21 & \\
 & 350,464 & 421,265 & 7.31 & 21 & \\
Double Mach reflection & 229,376 & 24,344 & 4.36 & 19 & 42\%\\
 & 917,504 & 51,104 & 18.2 & 20 & 40\%\\
 & 3,670,016 & 118,297 & 75.7 & 21 & 42\%\\
\bottomrule
\end{tabular}
\caption{Computations with shocks on moving meshes, $p=1$, one H200. For the Riemann problem the
time per step is the whole run time, including start-up, divided by the number of steps, and the
share of the mesh movement was not measured.}\label{tab:runs}
\end{table}

\subsection{Comparison with a multicore processor}

To compare with a CPU we isolated the mesh movement. The same algorithm, with the same element and
vertex passes, parameters and stopping rules, was written in C++ with OpenMP and run on 64 cores of
a two-socket AMD EPYC 7763 node. The GPU code was run on an A100, an RTX PRO 6000, an H100 and an H200. The H100 and H200 timings
differed by less than the run-to-run variation and are listed together as H100/H200. We made two comparisons.

\begin{figure}[tbp]
\centering
\includegraphics{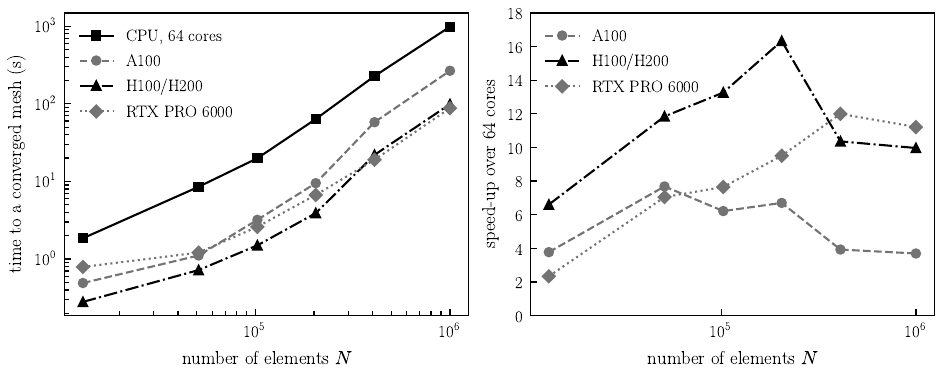}
\caption{Adaptation to a prescribed function: time to a converged mesh on the GPUs and on 64 CPU
cores (left) and the speed-up over the CPU code (right).}\label{fig:cpu}
\end{figure}

The first is the test of Section~\ref{sec:static}, adaptation of a mesh to a prescribed function
until it has converged. This takes a few hundred mesh steps with many stages each, so it measures
mostly the mesh equation. The two codes produce the same meshes: on $10^6$ elements the
interpolation error of $u$ and the equidistribution measure agree between the CPU and the GPUs. Table~\ref{tab:cpu} and Figure~\ref{fig:cpu} give the time to a converged mesh. From 51,076
elements upwards the GPUs are 4 to 17 times faster than the 64 cores.

The second comparison is closer to the conditions of a flow computation. The function of
Section~\ref{sec:static} is translated in $x$ at unit speed and the mesh follows it, so that each
time step performs the metric computation, nine stages of the mesh equation, the map back and the
checks. Table~\ref{tab:front} gives the time per step averaged over 400 steps. On 784 elements the
CPU and the GPUs take about the same time. On 102,400 elements and above the H100 and H200 are 19 to 21
times faster than the CPU, and the other two cards are 7 to 10 times faster.

The CPU timings are from single runs on a shared node, and repeated runs varied by a factor of 1.3
to 1.8. Neither code was tuned beyond a direct implementation of the algorithm, and only the mesh
movement was compared.

\begin{table}[tbp]
\centering
\begin{tabular}{@{}rrrrr@{}}
\toprule
$N$ & CPU, 64 cores & A100 & H100/H200 & RTX PRO 6000\\
\midrule
12,996 & 1.85 & 0.49 (3.8) & 0.28 (6.6) & 0.79 (2.3)\\
51,076 & 8.53 & 1.11 (7.7) & 0.72 (11.8) & 1.21 (7.0)\\
102,400 & 19.9 & 3.2 (6.3) & 1.5 (13.5) & 2.6 (7.6)\\
204,304 & 63.7 & 9.5 (6.7) & 3.9 (16.5) & 6.7 (9.4)\\
409,600 & 228 & 58 (3.9) & 22 (10.6) & 19 (11.8)\\
1,000,000 & 987 & 267 (3.7) & 99 (9.9) & 88 (11.2)\\
\bottomrule
\end{tabular}
\caption{Adaptation to a prescribed function: time in seconds to a converged mesh, with the speed-up
over the 64-core CPU code in parentheses.}\label{tab:cpu}
\end{table}

\begin{table}[tbp]
\centering
\begin{tabular}{@{}rrrrr@{}}
\toprule
$N$ & CPU, 64 cores & A100 & H100/H200 & RTX PRO 6000\\
\midrule
784 & 0.90 & 1.04 (0.9) & 0.82 (1.1) & 1.40 (0.6)\\
12,996 & 5.24 & 1.46 (3.6) & 0.98 (5.3) & 3.52 (1.5)\\
102,400 & 27.7 & 2.67 (10.3) & 1.47 (18.8) & 3.93 (7.0)\\
409,600 & 98.2 & 13.6 (7.2) & 5.12 (19.2) & 11.5 (8.5)\\
1,000,000 & 242 & & 11.5 (21.0) & \\
\bottomrule
\end{tabular}
\caption{Mesh following a moving front: time of one mesh step in milliseconds, averaged over 400
steps, with the speed-up over the 64-core CPU code in parentheses. The A100 and the RTX PRO 6000
were not timed on $10^6$ elements from a converged starting mesh.}\label{tab:front}
\end{table}

\FloatBarrier
\section{Conclusions}\label{sec:concl}

We have presented a GPU implementation of a variational moving mesh method on unstructured meshes
of triangles, coupled at every time step to a discontinuous Galerkin solver, with the whole time
loop on the device. Since the connectivity of the mesh does not change, all arrays keep their size
and layout, and the implementation consists of passes over the elements and over the vertices with
fixed neighbour lists. Sums of element contributions at the vertices are computed by a pass over
the vertices in which every thread reads a fixed number of entries, which avoids race conditions
without colouring. The mesh equation is stiff. We integrate it with an explicit stabilised
Runge--Kutta method, which needs only evaluations of its right-hand side and therefore uses the
same passes.

The mesh movement was verified on a prescribed function, and the coupled method on the Euler
equations. For a smooth vortex the observed order of accuracy on the moving mesh was 1.9, 3.1 and
3.8 for $p=1$, 2 and 3. For a two-dimensional Riemann problem the plane shocks were located more
accurately than on a uniform mesh with the same number of elements and were 9 to 11 times thinner,
and for the double Mach reflection the mesh followed the vortices that appear on the slip line as
the mesh is refined. The time spent on the mesh is nearly independent of the polynomial degree, so
its share of a time step falls as the degree rises, from 47--59\% at $p=1$ to 9--20\% at $p=3$. On
its own, the mesh movement was 4 to 21 times faster on one GPU than the same algorithm on 64
processor cores for meshes of $5\times10^4$ to $10^6$ elements.

Several directions remain for future work. The response time $\tau$ is at present chosen for each
problem, and a rule that selects it from the solution would remove a parameter. Since the time step
is set by the smallest element, local time stepping would reduce the number of steps on strongly
adapted meshes. The method can also be extended to domains with curved boundaries, on which the
boundary vertices slide along a curve, and to meshes of tetrahedra.

%
%
%
%
%

\section*{Acknowledgments} 
The author acknowledge the MIT Office of Research Computing and Data, as well as start up funds from MIT Schwarzman College of Computing for providing high performance computing resources that have contributed to the research results reported within this paper.

\bibliographystyle{unsrtnat}
\bibliography{paper}

\end{document}